\documentclass[11pt,letterpaper]{article}

\usepackage[margin=1in]{geometry}
\usepackage[T1]{fontenc}
\usepackage{lmodern}
\usepackage{amsmath,amssymb,amsthm,mathtools}
\usepackage{microtype}
\usepackage{xcolor}
\usepackage{booktabs}
\usepackage{enumitem}
\usepackage{tikz}
\usetikzlibrary{arrows.meta,calc,positioning,decorations.pathreplacing,decorations.pathmorphing}
\usepackage[colorlinks=true,linkcolor=blue!60!black,citecolor=green!40!black,urlcolor=blue!60!black]{hyperref}
\usepackage[capitalise,noabbrev,nameinlink]{cleveref}

\newtheorem{theorem}{Theorem}[section]
\newtheorem{lemma}[theorem]{Lemma}
\newtheorem{proposition}[theorem]{Proposition}
\newtheorem{corollary}[theorem]{Corollary}
\newtheorem{claim}[theorem]{Claim}
\theoremstyle{definition}
\newtheorem{definition}[theorem]{Definition}
\theoremstyle{remark}

\crefname{claim}{Claim}{Claims}
\crefname{figure}{Figure}{Figures}
\crefname{table}{Table}{Tables}

\newcommand{\CONGEST}{\textsf{CONGEST}}
\newcommand{\LOCAL}{\textsf{LOCAL}}
\newcommand{\cA}{\mathcal{A}}
\newcommand{\id}{\mathrm{id}}
\newcommand{\TV}{\mathrm{TV}}
\newcommand{\KL}[2]{\mathrm{D}\bigl(#1\,\big\|\,#2\bigr)}
\newcommand{\E}{\mathbb{E}}
\newcommand{\eps}{\varepsilon}
\newcommand{\Ptri}{P_{\triangle}}
\newcommand{\Rtri}{R_{\triangle}}
\newcommand{\Ttri}{T_{\triangle}}
\newcommand{\Gyes}{G_{\mathrm{yes}}}
\newcommand{\Gno}{G_{\mathrm{no}}}
\newcommand{\rev}{\mathrm{rev}}
\newcommand{\polylog}{\operatorname{polylog}}
\newcommand{\Prp}{\operatorname{Pr}'}

\newif\ifanonymous
\anonymousfalse 

\hypersetup{pdftitle={Distributed Triangle Detection Requires Omega(log n / log log n) Rounds}}
\ifanonymous\else\hypersetup{pdfauthor={Yoav Danieli and Tomer Waizer}}\fi

\begin{document}

\hypersetup{pageanchor=false}
\begin{titlepage}
\centering
\vspace*{1.5cm}
{\LARGE\bfseries\boldmath A Nearly Logarithmic Lower Bound for Triangle Detection in CONGEST\par}
\vspace{1.2cm}
\ifanonymous
{\large Anonymous submission\par}
\else
\begin{tabular}{c@{\hspace{4em}}c}
{\large Yoav Danieli} & {\large Tomer Waizer}\\[3pt]
\small\texttt{yoavd@campus.technion.ac.il} & \small\texttt{tomer.waizer@campus.technion.ac.il}
\end{tabular}\par
\vspace{8pt}
{\small Taub Faculty of Computer Science, Technion -- Israel Institute of Technology, Haifa, Israel\par}
\fi
\vspace{1.2cm}
\begin{minipage}{0.86\textwidth}
\small
\setlength{\parskip}{0.6em}
\begin{center}\textbf{Abstract}\end{center}
\noindent
We prove that triangle detection in the \CONGEST{} model requires $\Omega(\log n/\log\log n)$ rounds, even for randomized algorithms. Triangle detection is the simplest subgraph detection problem whose complexity in \CONGEST{} is open: the fastest algorithms take $\tilde O(n^{1/3})$ rounds, and the previous best lower bound, due to Assadi and Sundaresan (FOCS 2025), was $\Omega(\log\log n)$ rounds. Our result improves this lower bound exponentially.

Proving lower bounds for this problem is notoriously difficult. Reductions from two-party communication complexity, the standard source of \CONGEST{} lower bounds, provably fail for triangles, and polynomial lower bounds would imply breakthroughs in circuit complexity. In light of these barriers, $\Omega(\log n)$ rounds has been identified as the realistic target, and our bound comes within a $\log\log n$ factor of it.

\end{minipage}
\vfill
{\small\textbf{Keywords:} \CONGEST{} model, triangle detection, subgraph detection, lower bounds, information theory, distributed graph algorithms\par}
\end{titlepage}
\hypersetup{pageanchor=true}
\setcounter{page}{1}

\section{Introduction}\label{sec:intro}

Is there a triangle in the network? Few questions about the structure of a network are simpler to state. In distributed computing this question takes the following form. The $n$ vertices of a graph $G$ are processors that communicate in synchronous rounds over the edges of $G$. They must decide whether $G$ itself contains a triangle. If $G$ is triangle-free, every vertex outputs \emph{no}; otherwise at least one vertex must output \emph{yes}.

In the \LOCAL{} model~\cite{Lin92}, where messages have unbounded size, the problem is solved in a single round: every vertex sends the list of its neighbors to each of its neighbors, and every vertex of a triangle then sees it. In the \CONGEST{} model~\cite{Pel00}, where a message carries only $O(\log n)$ bits, the same strategy costs a vertex of degree $\Delta$ about $\Delta$ rounds, and it is not at all obvious how to do better. Triangle detection is therefore an unusual problem. It is as local as a problem can be, and its complexity is governed entirely by the bandwidth of the links. This makes it a natural test of how well we understand bandwidth as a resource in distributed computing, and it is a test that our current lower bound techniques fail~\cite{ACKL20,Cen21}.

In this paper we prove that triangle detection in \CONGEST{} requires $\Omega(\log n/\log\log n)$ rounds. This improves exponentially on the recent $\Omega(\log\log n)$ lower bound of Assadi and Sundaresan~\cite{AS25}, the first lower bound for the problem beyond a single round. We begin by reviewing the history of the problem.

\paragraph{A decade of algorithms.}
Algorithms for triangle detection and listing in \CONGEST{} have improved steadily. Izumi and Le Gall~\cite{IG17} gave the first sublinear algorithms. They used $\tilde O(n^{2/3})$ rounds for detection and $\tilde O(n^{3/4})$ rounds for listing, where listing means that every triangle is reported by some vertex. Chang, Pettie, and Zhang~\cite{CPZ19} brought expander decompositions to the problem and listed all triangles in $\tilde O(n^{1/2})$ rounds. Chang and Saranurak~\cite{CS19} then improved the decomposition and reached $\tilde O(n^{1/3})$ rounds; see also~\cite{CPSZ21}. Deterministic algorithms with essentially the same complexity followed~\cite{CS20,CLV22,CHS24}. For listing, this is the end of the story. Izumi and Le Gall~\cite{IG17} and Pandurangan, Robinson, and Scquizzato~\cite{PRS18} showed that $\tilde\Omega(n^{1/3})$ rounds are necessary. Their argument is information-theoretic: on a random graph, some vertex must list so many triangles that it has to learn about $\Omega(n^{4/3})$ edges it does not see, but it can receive only $\tilde O(n)$ bits per round.

\paragraph{Detection is a different matter.}
A detection algorithm outputs a single bit, so the counting argument above gives nothing. In other models, detection is known to be easier. In the congested clique~\cite{LPPP05}, where every two vertices can communicate directly, triangles can be listed in $O(n^{1/3}/\log n)$ rounds~\cite{DLP12}, which is optimal up to polylogarithmic factors~\cite{IG17,PRS18}. Detection, however, takes only $O(n^{1-2/\omega})=O(n^{0.158})$ rounds by fast matrix multiplication~\cite{CKKLPS19,ADVXXZ25}. In quantum \CONGEST{}, triangles can be detected in $\tilde O(n^{1/4})$ rounds~\cite{ILM20,CFLLO22}, while the information-theoretic lower bound for listing still applies~\cite{Cen21}. In classical \CONGEST{}, nobody knows whether detection is easier than listing. The best upper bound is still $\tilde O(n^{1/3})$, and determining the complexity of triangle detection is a well-known open problem~\cite{ACKL20,Cen21,AS25}.

\paragraph{Why lower bounds are hard.}
Two obstacles explain why lower bounds have been so elusive. The first is structural. Almost all lower bounds that exploit the limited bandwidth of \CONGEST{} come from two-party communication complexity~\cite{PR00,DHKKNPPW12,FHW12,ACKP21}. One splits the vertices between Alice and Bob, embeds a hard two-party problem such as set disjointness in the edges, and lets the players simulate the algorithm. Each round then costs only as many messages as there are edges between the two sides. For triangles this approach is doomed. However the vertices are split, two vertices of every triangle go to the same player, and that player sees all three edges of the triangle. It can therefore detect the triangle without any communication~\cite{ACKL20,FGKO18,Cen21}. A lower bound for triangle detection must treat every vertex as a separate player, with its own limited and inconsistent view of the computation.

The second obstacle is a barrier from circuit complexity. Drucker, Kuhn, and Oshman~\cite{DKO14} showed that super-constant lower bounds for decision problems in the congested clique would imply new circuit lower bounds. Building on this, Eden, Fiat, Fischer, Kuhn, and Oshman~\cite{EFFKO22} showed that a lower bound of $n^{\delta}$ rounds for triangle detection in \CONGEST{}, for any constant $\delta>0$, would imply circuit lower bounds far beyond current techniques. Assadi and Sundaresan~\cite{AS25} observed that even a lower bound of $n^{\Omega(1/\log\log n)}$ rounds would have a similar consequence, and that faster routing algorithms could lower this barrier to $\log^{c}n$ rounds for a large constant $c$. Realistic lower bounds for triangle detection are therefore far from polynomial.

\paragraph{From one round to $\log\log n$ rounds.}
For a long time, the only lower bounds ruled out one-round algorithms. Abboud, Censor-Hillel, Khoury, and Lenzen~\cite{ACKL20} introduced \emph{fooling views} and showed that a deterministic one-round algorithm needs bandwidth $\Omega(\Delta\log n)$. Fischer, Gonen, Kuhn, and Oshman~\cite{FGKO18} showed that a randomized one-round algorithm needs bandwidth $\Omega(\Delta)$. When every message is a single bit, deterministic algorithms need $\Omega(\log^* n)$ rounds~\cite{ACKL20}, and in fact $\Omega(\log n)$ rounds~\cite{FGKO18}. Drucker, Kuhn, and Oshman~\cite{DKO14} showed that deterministic algorithms in which every vertex sends the same message to all its neighbors need $n^{1-o(1)}$ rounds. For randomized algorithms, however, even in these weaker models nothing was known beyond the impossibility of one-round algorithms~\cite{AS25}.

Assadi and Sundaresan~\cite{AS25} recently broke this barrier. They proved that every algorithm, deterministic or randomized, needs $\Omega(\log\log n)$ rounds. Their argument is a round elimination in the style of recent lower bounds for broadcast models and multi-pass graph streaming~\cite{ANRW15,AKNS24,Ass23}, adapted to point-to-point communication. The hard instance for $r$ rounds hides an instance for $r-1$ rounds among a large amount of noise, whose size is polynomial in the size of the inner instance. The number of vertices therefore grows doubly exponentially with $r$, and $\Omega(\log\log n)$ is the natural limit of this approach. Assadi and Sundaresan named $\Omega(\log n)$ rounds as a realistic target in view of the circuit barriers, and wrote that reaching it would likely need new techniques. \Cref{tab:landscape} summarizes the state of the art.

\begin{table}[t]
\centering
\small
\renewcommand{\arraystretch}{1.15}
\begin{tabular}{@{}llll@{}}
\toprule
Problem & Model & Upper bound & Lower bound\\
\midrule
Listing & \CONGEST & $\tilde O(n^{1/3})$~\cite{CS19,CPSZ21} & $\tilde\Omega(n^{1/3})$~\cite{IG17,PRS18}\\
\addlinespace
Detection & congested clique & $O(n^{1-2/\omega})$~\cite{CKKLPS19} & barrier at $\omega(1)$~\cite{DKO14}\\
\addlinespace
Detection & quantum \CONGEST & $\tilde O(n^{1/4})$~\cite{ILM20} & ---\\
\addlinespace
Detection & \CONGEST & $\tilde O(n^{1/3})$~\cite{CS19,CPSZ21} & $2$ rounds~\cite{ACKL20,FGKO18}\\
 & & & $\Omega(\log\log n)$~\cite{AS25}\\
 & & & $\Omega(\log n/\log\log n)$ \textbf{(this paper)}\\
 & & & barrier at $n^{\Omega(1)}$~\cite{EFFKO22}\\
\bottomrule
\end{tabular}
\caption{The complexity of finding triangles. All bounds are in rounds for $O(\log n)$-bit messages. A ``barrier'' entry means that a lower bound of this order would imply new circuit lower bounds.}
\label{tab:landscape}
\end{table}

\subsection{Our result}\label{sec:result}

\begin{theorem}[Main theorem]\label{thm:main}
Every randomized \CONGEST{} algorithm that solves triangle detection on $n$-vertex graphs with success probability at least $2/3$ requires $\Omega(\log n/\log\log n)$ rounds.
\end{theorem}

\Cref{thm:main} improves the previous lower bound exponentially, and it comes within a $\log\log n$ factor of the $\Omega(\log n)$ target. It holds in a strong model: vertices know $n$ and the identifiers of their neighbors, they may use public randomness in addition to private coins, and the success probability $2/3$ can be replaced by $1/2+\eps$ for any constant $\eps>0$. Listing all triangles, or deciding for each vertex whether it lies on a triangle, is at least as hard as detection, so the same lower bound holds for these problems.

The lower bound is robust in two further ways. It holds even if all vertices know the number of edges and the degree sequence of the graph in advance (\cref{prop:degrees}). It also does not depend on the precise bandwidth: the same bound holds for messages of up to $\polylog n$ bits, and for every bandwidth $B\le n^{o(1)}$ our proof gives $\Omega(\log n/\log(B\log n))$ rounds (\cref{prop:bandwidth}).

\subsection{Technical overview}\label{sec:overview}

\begin{figure}[ht]
\centering
\begin{tikzpicture}[x=1cm,y=1cm,line cap=round]
  \coordinate (o1) at (0,0.95);
  \coordinate (o2) at (-0.85,-0.5);
  \coordinate (o3) at (0.85,-0.5);
  \foreach \c/\ang in {o1/90,o2/210,o3/330}{
    \foreach \da in {-32,0,32}{
      \pgfmathsetmacro{\angA}{\ang+\da}
      \path (\c) ++(\angA:1.05) coordinate (ch);
      \fill[gray!18] (ch) -- +(\angA-13:1.55) -- +(\angA+13:1.55) -- cycle;
      \draw[gray!60] (ch) -- +(\angA-13:1.55) (ch) -- +(\angA+13:1.55);
      \draw[black!70] (\c) -- (ch);
      \fill[black!70] (ch) circle (1.2pt);
    }
  }
  \foreach \da in {-32,0,32}{
    \pgfmathsetmacro{\angA}{90+\da}
    \path (o1) ++(\angA:1.05) ++(\angA:0.95) coordinate (tr);
    \draw[blue!60!black,thick,fill=blue!10] (tr) circle (0.16);
  }
  \path (o1) ++(122:1.05) ++(122:0.95) coordinate (trl);
  \node[blue!60!black,font=\scriptsize,anchor=east] at ($(trl)+(-0.3,0.12)$) {far test regions};
  \draw[very thick] (o1) -- (o2) (o1) -- (o3);
  \draw[very thick,red!75!black] (o2) -- (o3);
  \foreach \p in {o1,o2,o3}{\fill (\p) circle (2.1pt);}
  \node[left=3pt]  at (o1) {$o_1$};
  \node[above left=0pt and 1pt] at (o2) {$o_2$};
  \node[above right=0pt and 1pt] at (o3) {$o_3$};
  \node[red!75!black,font=\scriptsize,below=2pt] at ($(o2)!0.5!(o3)$) {deleted in $\Gno$};
  \path (o3) ++(330:1.05) ++(343:1.55) coordinate (leaf);
  \draw[decorate,decoration={snake,amplitude=1.2pt,segment length=5pt},gray] (leaf) -- ++(0.95,-0.25) node[right,black,font=\scriptsize]{path on $n-M$ vertices};
\end{tikzpicture}
\caption{The hard instances, with $d=\lceil\log^6 n\rceil$. The yes-instance $\Gyes$ is a triangle $o_1o_2o_3$ in which every vertex has $d-2$ further children; three of them are drawn. Every other vertex of depth less than $L=\Theta(r)$ has $d-1$ children, so the shaded cones are trees of depth $L-1$. A path attached to one leaf pads the graph to $n$ vertices. The no-instance $\Gno$ is obtained by deleting the edge $o_2o_3$, and it is a tree. The far test regions, one in the subtree of each child of $o_1$, are used in \cref{sec:proof} to handle the rule that a single \emph{yes} suffices.}
\label{fig:instance}
\end{figure}
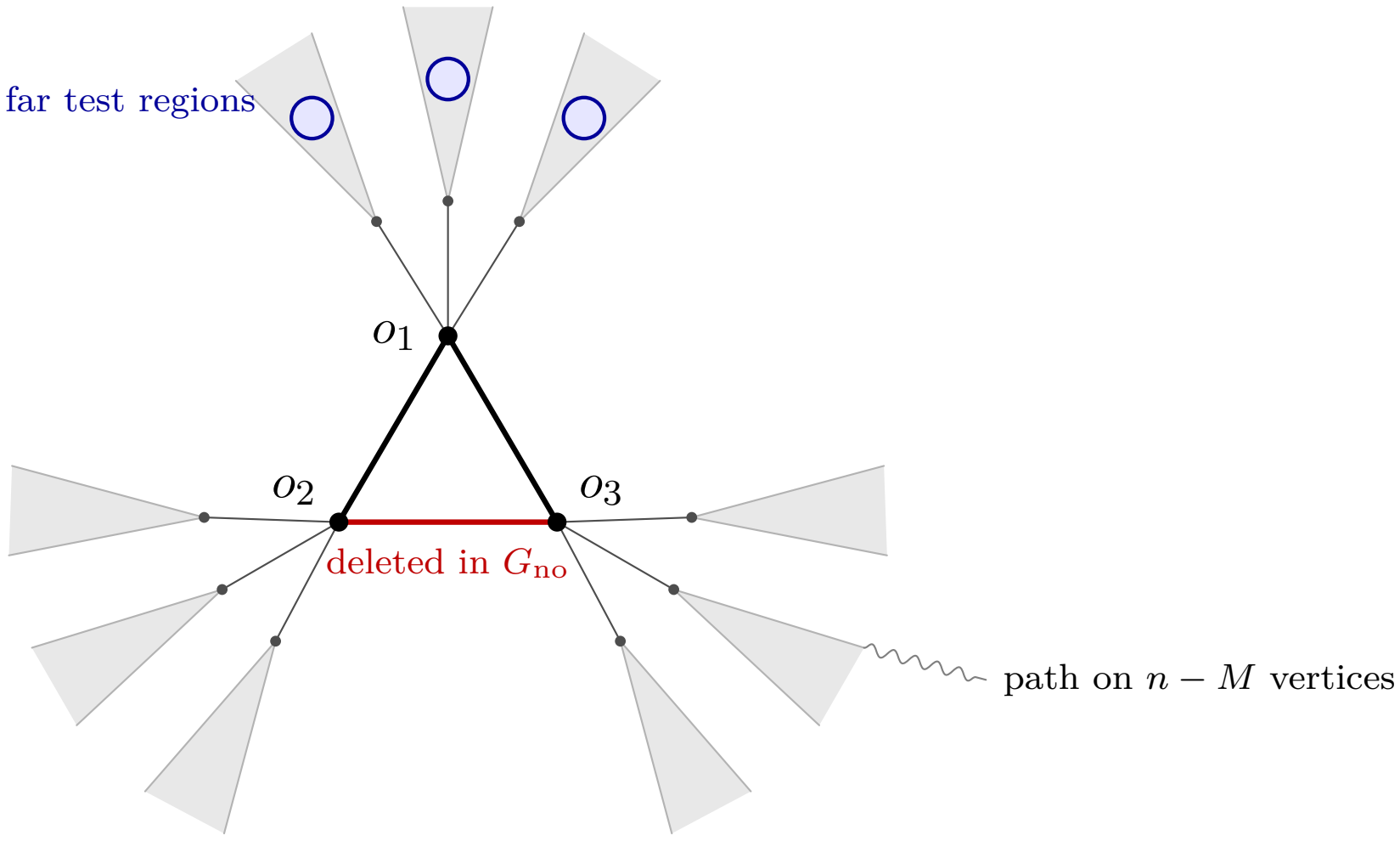

\paragraph{The hard instance.}
Our hard instances are as simple as possible; see \cref{fig:instance}. Let $d$ be polylogarithmic in $n$. The yes-instance is a triangle in which every vertex has $d-2$ further neighbors, completed to a tree-like graph of depth $L=\Theta(r)$ around the triangle in which all internal vertices have degree $d$. A path pads it to exactly $n$ vertices. The no-instance is obtained by deleting one edge of the triangle, which leaves a tree. A vertex of the triangle has $d$ neighbors, two of which are adjacent. To notice this, it must learn something about the neighborhoods of its neighbors, but within $r$ rounds only $rB$ bits cross each edge.

Suppose first that $u$ and $v$ are two players connected by a single channel. Then deciding whether the edge $uv$ lies on a triangle amounts to deciding whether $N(u)\cap N(v)$ is empty. This is set disjointness, which needs $\Omega(d)$ bits of communication~\cite{KS92,Raz92,HW07}. The third vertex $w$ of the triangle complicates matters. It knows that both $u$ and $v$ are its neighbors, but it does not know that they are adjacent to each other, and to $w$ they are just two of its $d$ neighbors. Each vertex of the triangle holds one piece of evidence and does not know which of its $d$ edges lead to the other pieces.

To turn this intuition into a proof we compare an execution on the triangle with an execution on the infinite $d$-regular tree $T_d$, where every vertex has the same local structure. The core of the paper is a local indistinguishability theorem (\cref{thm:local}). For every $r$-round protocol with $B$-bit messages, the view of a triangle vertex, meaning the messages on its two triangle edges together with everything inside its own subtrees, is within total variation distance
\[
  \delta=O\Bigl(\sqrt{(rB+\log n)/\sqrt d}\,\Bigr)
\]
of the view of a vertex of $T_d$. The proof has three steps, and a fourth step turns the local statement into a global lower bound.

\paragraph{Step 1: decorrelating the edges of a vertex.}
Consider the root $o$ of $T_d$ and the records $X_1,\dots,X_d$ of its $d$ edges, that is, the identifier of the neighbor and the messages in both directions. By symmetry these records are exchangeable, but they can be strongly correlated, because $o$ may send the same message on every edge. Their total correlation is limited, though, since each record has entropy at most $h\approx\log n+2rB$. By the chain rule, conditioning on the records $S$ of fewer than $\sqrt d$ other edges leaves two designated edges nearly independent: $I(X_1;X_2\mid A,S)\le h/\sqrt d$, where $A$ is the identifier of $o$ (\cref{lem:pinning}). This is the \emph{pinning} phenomenon known from statistical physics and approximation algorithms~\cite{Mon08,RT12,BRS11,CKPZ18}.

\paragraph{Step 2: restoring the order of time.}
Conditioning on $S$ has a cost. The sample $S$ contains messages from all rounds, so the conditional law of $X_1$ given $S$ is not produced by any protocol. In particular, the neighbor at the far end of $e_1$ knows nothing about $S$. We therefore replace the root by a \emph{causal substitute}. It draws its sample $S$ in advance, as a random seed, and then chooses each message on a designated edge from the conditional law of that message given $S$ and the history of that edge. The far end of the edge stays genuine and answers whatever it receives. The cost of this replacement, measured in KL divergence, is $\sum_t I(Y_{1,t};S\mid C_{1,t})$. This is the extra information that the seed carries about the replies on $e_1$, beyond what the history $C_{1,t}$ of the edge already reveals.

To bound it we use a \emph{tree factorization}. In a tree, the $d$ branches below the root answer independently given the root's messages (\cref{lem:factorization}). Hence the predictive power of $S$ over the replies on all $d$ edges together is at most $H(S)\le\sqrt d\cdot h$, and by symmetry each non-sampled edge receives a share of at most about $h/\sqrt d$ (\cref{lem:budget}).

\paragraph{Step 3: closing the cycle.}
The triangle is not a tree, and this is where the substitute pays off. In the \emph{substituted} world every vertex draws its own seed, and on every edge the two endpoints run a two-party protocol that uses only their own seeds. The three edges of a substituted triangle then evolve independently given the seeds. Consequently the view of a substituted triangle vertex is distributed exactly like the view of the middle vertex of a substituted path. The path lives inside $T_d$, so we can compare it with the real execution. The likelihoods of the real and the substituted path factor into one local term per vertex, $P^+=\prod_v F_v$ and $R^+=\prod_v G_v$. The KL divergence is the expectation of $\log(P^+/R^+)$, so by linearity of expectation it is the sum of the local divergences. No independence between the three vertices is needed.

\begin{figure}[t]
\centering
\begin{tikzpicture}[x=1cm,y=1cm,line cap=round,
  real/.style={fill=black},
  subst/.style={draw=black,fill=white,thick}]
  \begin{scope}[shift={(0,0)}]
    \coordinate (a) at (0,0.95); \coordinate (b) at (-0.8,-0.25); \coordinate (c) at (0.8,-0.25);
    \foreach \p/\ang in {a/90,b/210,c/330}{\foreach \da in {-25,0,25}{\draw[gray!60] (\p) -- +(\ang+\da:0.42);}}
    \draw[thick] (a)--(b)--(c)--cycle;
    \foreach \p in {a,b,c}{\fill (\p) circle (2.2pt);}
    \node[font=\small,align=center] at (0,-1.05) {actual triangle\\$\Ptri$};
  \end{scope}
  \begin{scope}[shift={(3.9,0)}]
    \coordinate (a) at (0,0.95); \coordinate (b) at (-0.8,-0.25); \coordinate (c) at (0.8,-0.25);
    \draw[thick,dashed] (a)--(b)--(c)--cycle;
    \foreach \p in {a,b,c}{\draw[subst] (\p) circle (2.4pt);}
    \node[font=\small,align=center] at (0,-1.05) {substituted triangle\\$\Rtri$};
  \end{scope}
  \begin{scope}[shift={(7.8,0)}]
    \coordinate (a) at (0,0.95); \coordinate (b) at (-0.8,-0.25); \coordinate (c) at (0.8,-0.25);
    \draw[thick,dashed] (b)--(a)--(c);
    \foreach \p in {a,b,c}{\draw[subst] (\p) circle (2.4pt);}
    \node[font=\small,align=center] at (0,-1.05) {substituted path\\$R^+$};
  \end{scope}
  \begin{scope}[shift={(11.7,0)}]
    \coordinate (a) at (0,0.95); \coordinate (b) at (-0.8,-0.25); \coordinate (c) at (0.8,-0.25);
    \foreach \p/\ang in {a/90,b/210,c/330}{\foreach \da in {-25,0,25}{\draw[gray!60] (\p) -- +(\ang+\da:0.42);}}
    \foreach \da in {-30,0,30}{\draw[gray!60] (b) -- +(150+\da:0.42); \draw[gray!60] (c) -- +(30+\da:0.42);}
    \draw[thick] (b)--(a)--(c);
    \foreach \p in {a,b,c}{\fill (\p) circle (2.2pt);}
    \node[font=\small,align=center] at (0,-1.05) {actual path in $T_d$\\$P^+$};
  \end{scope}
  \draw[{Latex[length=2mm]}-{Latex[length=2mm]}] (1.15,0.35) -- (2.75,0.35) node[midway,above,font=\scriptsize,align=center] {$\TV\le 9\delta$\\[-1pt] \cref{lem:triangle}};
  \draw[{Latex[length=2mm]}-{Latex[length=2mm]}] (5.05,0.35) -- (6.65,0.35) node[midway,above,font=\scriptsize,align=center] {same local views\\[-1pt] \cref{lem:marginals}};
  \draw[{Latex[length=2mm]}-{Latex[length=2mm]}] (8.95,0.35) -- (10.55,0.35) node[midway,above,font=\scriptsize,align=center] {$\mathrm{D}\le\delta^2$\\[-1pt] \cref{lem:path}};
\end{tikzpicture}
\caption{The chain of comparisons behind the local indistinguishability theorem. Filled vertices run the real algorithm with real subtrees, shown as gray stubs. Hollow vertices are causal substitutes that draw a seed and then talk using only the seed and the history of each edge. The middle comparison is an identity of local marginals. The outer two are quantitative.}
\label{fig:roadmap}
\end{figure}
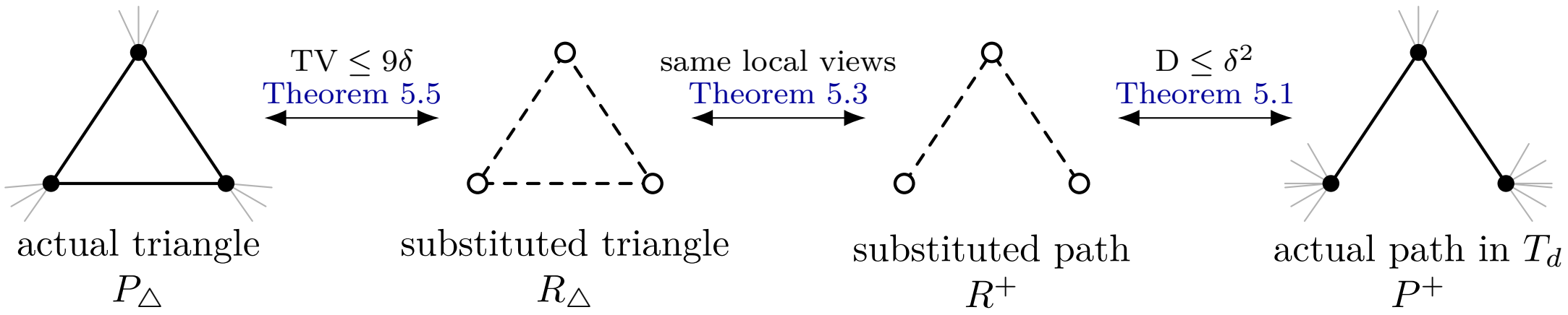

The real triangle factors in the same way, $\Ptri=\prod_v F_v$ and $\Rtri=\prod_v G_v$. Expectations under $\Ptri$, however, are exactly what we do not control. Instead we write the total variation distance as an expectation under the substituted law and bound it by local \emph{deficits}:
\[
  \TV(\Ptri,\Rtri)=\E_{\Rtri}\Bigl(1-\prod_v \frac{F_v}{G_v}\Bigr)_{\!+}\le\sum_v\E_{\Rtri}\Bigl(1-\frac{F_v}{G_v}\Bigr)_{\!+} .
\]
Each term on the right depends only on the marginal of $\Rtri$ at a single vertex, which is the same as in the substituted path, where we already have control. The real triangle therefore inherits the bounds of the path (\cref{lem:triangle}). \Cref{fig:roadmap} shows the chain of comparisons.

\paragraph{Step 4: from local to global.}
In our model, a single vertex saying \emph{yes} makes the whole network accept. The local theorem shows that the vertices near the triangle say \emph{yes} with probability at most $p+O(\delta)$, where $p$ is the corresponding probability at a vertex of $T_d$. The no-instance contains $m$ regions, far from the deleted edge, that look exactly like neighborhoods of $T_d$; each of them says \emph{yes} independently with probability $p$. If the algorithm accepts the yes-instance and rejects the no-instance, it must say yes near the triangle and stay silent in all $m$ far regions. We show that this happens with probability at most
\[3(p+10\delta)(1-p)^m+o(1)\le\frac{3}{m+1}+30\delta+o(1),\]
whatever the value of $p$.

\paragraph{Where $\log n/\log\log n$ comes from.}
The local error $\delta$ is small once $d\gg(rB)^2$, so $d$ can be polylogarithmic. On the other hand, the triangle must be surrounded by a $d$-regular tree of depth $\Theta(r)$, which needs $d^{\Theta(r)}\le n$ vertices. With $d=\log^6 n$ this allows $r=\Theta(\log n/\log\log n)$. This is where our approach departs from round elimination. There, the instance for $r$ rounds hides the instance for $r-1$ rounds among polynomially more vertices, so the number of vertices grows doubly exponentially with $r$. Our instance is not recursive: all $r$ rounds are handled at once by a single information budget, and an extra round costs only one more level of the tree.

\subsection{Further related work}

\paragraph{Subgraph finding.}
Among small subgraphs, the triangle is the one whose detection complexity in \CONGEST{} is the most puzzling. For larger subgraphs, two-party reductions work and give polynomial lower bounds. Detecting a $4$-cycle takes $\tilde\Theta(\sqrt n)$ rounds~\cite{DKO14}. Detecting an even cycle needs $\tilde\Omega(\sqrt n)$ rounds~\cite{KR17}, detecting an odd cycle of length at least five needs $\tilde\Omega(n)$ rounds~\cite{DKO14}, and detecting a $4$-clique needs $\tilde\Omega(\sqrt n)$ rounds~\cite{CK18}. On the algorithmic side, cliques of size $p$ can be listed in $\tilde O(n^{1-2/p})$ rounds~\cite{EFFKO22,CGL20,CCLL21,CLV22}, and even cycles can be detected in sublinear time~\cite{FGKO18,EFFKO22,CFGLLO20}. In distributed property testing, where only graphs that are far from triangle-free must be rejected, triangle-freeness can be tested in a number of rounds that depends only on the distance parameter~\cite{CFSV19,EFFGLMMOORT17,FO19}. We refer to the survey of Censor-Hillel~\cite{Cen21} for a comprehensive overview.

\paragraph{Lower bound techniques.}
Lower bounds in the \LOCAL{} model rest on indistinguishability. If two vertices see isomorphic neighborhoods of radius $r$, then no $r$-round algorithm can tell them apart~\cite{Lin92,KMW16}. Round elimination turned this principle into an automatic tool~\cite{Bra19,BBHORS21,Suo20}. These arguments need tree-like neighborhoods of large radius, so they face the same tension between degree and radius that limits our bound. Bandwidth-based lower bounds have mostly relied on two-party communication complexity~\cite{PR00,DHKKNPPW12,FHW12,ACKP21}. Fooling views~\cite{ACKL20} and the round elimination of Assadi and Sundaresan~\cite{AS25} are notable exceptions. The latter descends from the round elimination lemma of communication complexity~\cite{MNSW98} and its recent use in broadcast and streaming models~\cite{ANRW15,AKNS24,Ass23}. Our approach is different. We argue directly about an execution, and the information-theoretic tools we need are elementary~\cite{CT06,BJKS04}. Our pinning step follows the global-correlation arguments of~\cite{Mon08,RT12,BRS11,CKPZ18}. What is new is the setting: the variables are transcripts of an interactive protocol, and conditioning on them destroys causality, which we must then restore.

\subsection{Organization}

\Cref{sec:prelims} fixes the model and the notation. \Cref{sec:tree} studies the execution on the regular tree and proves the pinning and prediction-budget lemmas. \Cref{sec:substitute} introduces the causal substitute. \Cref{sec:triangle} transfers the comparison from a path to the triangle and proves the local indistinguishability theorem. \Cref{sec:proof} proves \cref{thm:main}. \Cref{sec:extensions} shows that the lower bound survives knowledge of the degree sequence and extends to other bandwidths, and \cref{sec:open} discusses open problems.

\section{Preliminaries}\label{sec:prelims}

\paragraph{The model.}
We work in the \CONGEST{} model~\cite{Pel00} with bandwidth $B$. The network is a connected simple graph $G=(V,E)$ with $n=|V|$. Every vertex $v$ has an identifier $\id(v)$, and we assume that the identifiers form a permutation of $[n]=\{1,\dots,n\}$; restricting the identifiers in this way only strengthens a lower bound. Initially, every vertex knows $n$, its own identifier, and the identifiers of its neighbors. A lower bound in this model also holds when vertices initially know only their degree. Computation proceeds in synchronous rounds. In every round each vertex may send a different message of at most $B$ bits to each of its neighbors. Messages sent in a round are received at the end of that round, and local computation is free. Every vertex has a private random string, and all vertices share a public random string.\footnote{Some formalizations also give every vertex a numbering of its incident edges (ports). Our lower bound allows this, with port numberings chosen independently and uniformly at random. If every vertex is also told its port number at the far end of each edge, this can be simulated by one additional round.} After $r$ rounds each vertex outputs \emph{yes} or \emph{no}, and the network \emph{accepts} if at least one vertex outputs yes. An algorithm \emph{solves triangle detection with success probability $1/2+\eps$} if for every input, consisting of a graph, an identifier assignment and a port numbering, it accepts with probability at least $1/2+\eps$ when the graph contains a triangle and rejects with probability at least $1/2+\eps$ otherwise. Unless stated otherwise $B=O(\log n)$. An algorithm that runs for fewer than $r$ rounds can be padded with silent rounds, so we may assume that it runs for exactly $r$ rounds.

\paragraph{Graphs.}
We write $T_d$ for the infinite $d$-regular tree. If $e$ is an edge at a vertex $x$ and $e$ is a bridge, the \emph{branch of $x$ at $e$} is the connected component of the graph minus $e$ that does not contain $x$.

\paragraph{Information theory.}
We use standard notions from information theory~\cite{CT06}. All random variables take finitely many values and all logarithms are to base two. We write $H(X)$ for entropy, $H(X\mid Y)$ for conditional entropy, and $I(X;Y\mid Z)=H(X\mid Z)-H(X\mid Y,Z)$ for conditional mutual information. We use the chain rule $I(X;Y_1,\dots,Y_m\mid Z)=\sum_{j=1}^m I(X;Y_j\mid Z,Y_1,\dots,Y_{j-1})$, the facts that mutual information is nonnegative and conditioning does not increase entropy, subadditivity $H(Y_1,\dots,Y_m\mid Z)\le\sum_j H(Y_j\mid Z)$, and the identity $I(X;Y\mid Z)=H(Y\mid Z)$ when $Y$ is a function of $X$.

For distributions $P,Q$ on a finite set, the KL divergence is $\KL{P}{Q}=\sum_z P(z)\log\bigl(P(z)/Q(z)\bigr)$. It is infinite unless $Q(z)>0$ whenever $P(z)>0$. The total variation distance is
\[
  \TV(P,Q)=\tfrac12\sum_z|P(z)-Q(z)|=\sum_z\bigl(P(z)-Q(z)\bigr)_+=\sum_z\bigl(Q(z)-P(z)\bigr)_+,
\]
where $x_+=\max(x,0)$. We use the following standard facts.
\begin{enumerate}[label=(F\arabic*),leftmargin=3em,itemsep=1pt]
\item\label{F:chain} \emph{Chain rule.} If $P$ and $Q$ are laws of $(W_1,\dots,W_m)$, then $\KL{P}{Q}=\sum_{j=1}^m\E_{P}\bigl[\KL{P(W_j\mid W_{<j})}{Q(W_j\mid W_{<j})}\bigr]$.
\item\label{F:mi} \emph{Mutual information as divergence.} $I(X;Y\mid Z)=\E_Z\bigl[\KL{P_{XY\mid Z}}{P_{X\mid Z}\otimes P_{Y\mid Z}}\bigr]$. Also $\E_{Y,Z}\bigl[\KL{P_{X\mid Y,Z}}{P_{X\mid Z}}\bigr]=I(X;Y\mid Z)$.
\item\label{F:pinsker} \emph{Pinsker's inequality.} $\TV(P,Q)\le\sqrt{(\ln 2/2)\,\KL{P}{Q}}\le\sqrt{\KL{P}{Q}}$.
\item\label{F:dp} \emph{Data processing.} Applying the same Markov kernel to $P$ and $Q$, for instance taking the same marginal, does not increase their total variation distance or their KL divergence.
\item\label{F:test} \emph{Test functions.} If $f$ takes values in $[0,1]$, then $|\E_P f-\E_Q f|\le\TV(P,Q)$.
\end{enumerate}
Random variables $X_1,\dots,X_d$ are \emph{exchangeable given $A$} if for every permutation $\pi$ of $[d]$ the tuple $(A,X_{\pi(1)},\dots,X_{\pi(d)})$ has the same law as $(A,X_1,\dots,X_d)$.

\section{The regular tree experiment}\label{sec:tree}

Throughout \cref{sec:tree,sec:substitute,sec:triangle} we fix an $r$-round algorithm $\cA$ with bandwidth $B$, the values $n$, $r$ and $B$, an integer $d\ge4$, and a value of the public random string. All probabilities are conditional on this value. Nothing in these sections depends on whether $\cA$ is correct: we only study how its messages are distributed.

\paragraph{The experiment.}
Every vertex $x$ of $T_d$ independently receives an identifier $\id(x)$ drawn from the uniform distribution $\mu$ on $[n]$, a private random string, and a uniformly random port numbering. We call these the \emph{data} of $x$. Every vertex runs $\cA$ for $r$ rounds, as if it were a vertex of an $n$-vertex graph with identifier $\id(x)$. Identifiers may repeat, so a vertex may see a view that never occurs in a legal execution, for instance two neighbors with the same identifier. On such views we let $\cA$ follow an arbitrary fixed extension that respects the bandwidth bound. This extension is only a device of the analysis. In \cref{sec:proof} identifiers are distinct, and the analysis there handles the difference. Information travels one edge per round. Hence the messages that a vertex sends, and its output, are determined by the data within distance $r+1$ of it, and all random variables below depend on finitely many independent random choices.

\paragraph{Records.}
Fix a root $o$ with incident edges $e_1,\dots,e_d$ leading to neighbors $x_1,\dots,x_d$. The indices are external names, invisible to the algorithm. Let $A:=\id(o)$. For $i\in[d]$ let $Y_{i,0}:=\id(x_i)$, and for $t\in[r]$ let $U_{i,t}$ and $Y_{i,t}$ be the messages that $o$ sends and receives on $e_i$ in round $t$. The \emph{record} of $e_i$ is
\[
  X_i:=(Y_{i,0},U_{i,1},Y_{i,1},\dots,U_{i,r},Y_{i,r}).
\]
We let a silent edge carry the empty message. Then all messages come from an alphabet $\Sigma$ of size at most $2^{B+1}$, and
\begin{equation}\label{eq:h}
  H(X_i)\le h:=\log n+2r(B+1).
\end{equation}

\begin{lemma}[Symmetry]\label{lem:symmetry}
\leavevmode
\begin{enumerate}[label=(\alph*),itemsep=1pt]
\item The records $X_1,\dots,X_d$ are exchangeable given $A$.
\item Let $x,x'$ be vertices of $T_d$ and let $\pi$ be a bijection from the edges at $x$ to the edges at $x'$. After renaming edges via $\pi$, the execution seen from $x$ has the same law as the execution seen from $x'$.
\end{enumerate}
\end{lemma}

\begin{proof}
There is an automorphism $g$ of $T_d$ with $g(x)=x'$ that agrees with $\pi$ on the edges at $x$. Move the data along $g$. Vertex $g(y)$ receives the identifier and private string of $y$, together with the port numbering of $y$ composed with $g^{-1}$. The moved data has the same law as the original data, because the data of different vertices are independent and identically distributed and port numberings are uniform. The algorithm sees identifiers and ports but never the external names of edges. Its execution on the moved data is therefore the image under $g$ of its execution on the original data. This proves (b), and (a) is the special case $x=x'=o$.
\end{proof}

\subsection{Pinning}

\begin{lemma}[Pinning]\label{lem:pinning}
Let $K:=\lfloor\sqrt d\rfloor$. There is $k\in\{0,1,\dots,K-1\}$ such that the list $S:=(X_3,\dots,X_{k+2})$ satisfies
\begin{equation}\label{eq:pinning}
  I(X_1;X_2\mid A,S)\le\frac hK\qquad\text{and}\qquad H(S\mid A)\le kh.
\end{equation}
\end{lemma}

\begin{proof}
Since $d\ge4$ we have $K+1\le d$. By the chain rule,
\[
  \sum_{j=0}^{K-1}I(X_1;X_{j+2}\mid A,X_2,\dots,X_{j+1})=I(X_1;X_2,\dots,X_{K+1}\mid A)\le H(X_1)\le h,
\]
where the list of conditioning records is empty for $j=0$. Hence some term, say the one with $j=k$, is at most $h/K$. Exchangeability (\cref{lem:symmetry}) lets us exchange the names of $e_2$ and $e_{k+2}$ and rename $e_3,\dots,e_{k+1}$. Hence that term equals $I(X_1;X_2\mid A,X_3,\dots,X_{k+2})$. Finally, $H(S\mid A)\le\sum_{j=3}^{k+2}H(X_j)\le kh$.
\end{proof}

We fix $k$ for the rest of the analysis. It may depend on the public random string, but the bounds in~\eqref{eq:pinning} do not. We call $e_3,\dots,e_{k+2}$ the \emph{sample edges} of $o$ and $S$ its \emph{sample}. More generally, whenever a vertex comes with one or two \emph{designated} incident edges, its sample is the list of records of $k$ further incident edges. These edges are fixed in advance and are distinct from each other and from the designated edges. By \cref{lem:symmetry} the particular choice does not matter. Designated edges and samples are tools of the analysis, and the algorithm does not know about them.

\subsection{Histories and the tree factorization}

For $i\in[d]$ and $t\in[r]$ let
\[
  D_{i,t}:=(A,Y_{i,0},U_{i,1},Y_{i,1},\dots,U_{i,t-1},Y_{i,t-1}),\qquad C_{i,t}:=(D_{i,t},U_{i,t}),
\]
and let $C_{i,0}:=A$. Thus $D_{i,t}$ is the history of $e_i$ as seen by $o$ just before it sends in round $t$, and $C_{i,t}$ is the history just before it receives. We write $C_t:=(C_{1,t},\dots,C_{d,t})$ and $Y_t:=(Y_{1,t},\dots,Y_{d,t})$.

Removing $e_1,\dots,e_d$ splits $T_d$ into the root and $d$ branches. Let $\Omega_0$ be the data of $o$, including $A$, and let $\Omega_i$ be the data of all vertices in the branch of $o$ at $e_i$. These $d+1$ random objects are independent, and after a fixed identification of the branches with each other, $\Omega_1,\dots,\Omega_d$ are identically distributed. The vertex $x_i$ learns about the rest of the tree only through $e_i$, and it knows $A$ from the start. A message sent in round $t$ cannot depend on messages received in the same round. Hence there are deterministic functions $\Phi_{i,t}$ and $\Psi_t$ such that
\begin{equation}\label{eq:structure}
  U_{i,t}=\Phi_{i,t}\bigl(\Omega_0;(Y_{j,s})_{j\in[d],\,0\le s<t}\bigr)\qquad\text{and}\qquad Y_{i,t}=\Psi_t\bigl(\Omega_i;A,U_{i,1},\dots,U_{i,t-1}\bigr),
\end{equation}
where $\Psi_t$ is the same function for all $i$.

\paragraph{Branch weights and the reply kernel.}
Let $a$ be an identifier and let $\tau=(b,u_1,y_1,\dots,u_t,y_t)$ be a sequence. The \emph{branch weight} of $(a,\tau)$ is
\[
  \omega(a;\tau):=\Pr\bigl[\Psi_s(\Omega_1;a,u_1,\dots,u_{s-1})=y_s\text{ for all }s\in[t]\bigm|\id(x_1)=b\bigr].
\]
This is the probability that a branch whose top vertex has identifier $b$ answers the messages $u_1,\dots,u_t$ of a root with identifier $a$ by $y_1,\dots,y_t$. For a history $c=(a,b,u_1,y_1,\dots,u_{t-1},y_{t-1},u_t)$ with $t\ge1$, the \emph{reply kernel} is
\[
  \kappa_t(y\mid c):=\frac{\omega(a;b,u_1,y_1,\dots,u_t,y)}{\omega(a;b,u_1,y_1,\dots,u_{t-1},y_{t-1})}
\]
if the denominator is positive, and a fixed distribution on $\Sigma$ otherwise. We also set $\kappa_0(\cdot\mid a):=\mu$. The kernel describes how a genuine branch responds to whatever the root sends. Since $\Psi_t$ does not read $u_t$, neither does $\kappa_t$. Multiplying the kernels along a complete sequence telescopes:
\begin{equation}\label{eq:telescope}
  \prod_{t=1}^r\kappa_t\bigl(y_t\bigm|a,b,u_1,y_1,\dots,u_t\bigr)=\omega(a;b,u_1,y_1,\dots,u_r,y_r).
\end{equation}
Indeed, if $\omega$ first vanishes after step $t$, then the $t$-th factor is zero.

\begin{lemma}[Tree factorization]\label{lem:factorization}
Let $t\in\{0,\dots,r\}$ and let $c=(c_1,\dots,c_d)$ satisfy $\Pr[C_t=c]>0$. Then for all $y=(y_1,\dots,y_d)$,
\[
  \Pr[Y_t=y\mid C_t=c]=\prod_{i=1}^d\kappa_t(y_i\mid c_i).
\]
In particular $Y_{1,t},\dots,Y_{d,t}$ are independent given $C_t$, and $\Pr[Y_{i,t}=y_i\mid C_{i,t}=c_i]=\kappa_t(y_i\mid c_i)$.
\end{lemma}

\begin{proof}
For $t=0$ the claim says that the identifiers of the neighbors of $o$ are independent, uniform, and independent of $A$. Let $t\ge1$ and write $c_i=(a,b_i,u_{i,1},y_{i,1},\dots,u_{i,t})$ and $y_{i,0}:=b_i$. By~\eqref{eq:structure} the event $\{C_t=c\}$ is the intersection of
\[
  \mathcal E_0:=\bigl\{A=a\text{ and }\Phi_{i,s}\bigl(\Omega_0;(y_{j,s'})_{j\in[d],\,s'<s}\bigr)=u_{i,s}\text{ for all }i\in[d],\,s\in[t]\bigr\}
\]
and, for $i\in[d]$,
\[
  \mathcal E_i:=\bigl\{\id(x_i)=b_i\text{ and }\Psi_s(\Omega_i;a,u_{i,1},\dots,u_{i,s-1})=y_{i,s}\text{ for all }s\in[t-1]\bigr\}.
\]
If all these conditions hold, then by induction on the round the execution produces exactly the messages prescribed by $c$. The converse is clear. The event $\mathcal E_0$ depends only on $\Omega_0$, and $\mathcal E_i$ depends only on $\Omega_i$. Since $\Omega_0,\dots,\Omega_d$ are independent, they remain independent given $C_t=c$, and $\Omega_i$ then has its original law conditioned on $\mathcal E_i$. The reply $Y_{i,t}=\Psi_t(\Omega_i;a,u_{i,1},\dots,u_{i,t-1})$ is a function of $\Omega_i$. Therefore the replies are conditionally independent, and
\[
  \Pr[Y_{i,t}=y\mid C_t=c]=\Pr\bigl[\Psi_t(\Omega_i;a,u_{i,1},\dots,u_{i,t-1})=y\bigm|\mathcal E_i\bigr]=\kappa_t(y\mid c_i).
\]
The last expression depends on $c$ only through $c_i$, so averaging over $c$ with $c_i$ fixed gives the last claim.
\end{proof}

\subsection{The prediction budget}

The next lemma is the heart of the argument. It bounds how well the sample, which includes messages sent long after round $t$, can predict the replies on a non-sampled edge. It uses the tree structure only through \cref{lem:factorization}, and only before conditioning on the sample.

\begin{lemma}[Prediction budget]\label{lem:budget}
For every $i\in[d]\setminus\{3,\dots,k+2\}$,
\begin{equation}\label{eq:budget}
  \sum_{t=0}^r I(Y_{i,t};S\mid C_{i,t})\le\frac{kh}{d-k}\le\alpha,\qquad\text{where }\alpha:=\frac{Kh}{d-K}.
\end{equation}
\end{lemma}

\begin{proof}
Fix $t$. By \cref{lem:factorization} the replies are independent given $C_t$, and their conditional laws depend only on the corresponding $C_{i,t}$, so $H(Y_t\mid C_t)=\sum_i H(Y_{i,t}\mid C_{i,t})$. Since $C_{i,t}$ is a function of $C_t$, conditioning on $C_t$ instead of $C_{i,t}$ does not increase entropy. Together with subadditivity this gives
\[
  \sum_{i=1}^d I(Y_{i,t};S\mid C_{i,t})
  =H(Y_t\mid C_t)-\sum_{i=1}^d H(Y_{i,t}\mid C_{i,t},S)
  \le H(Y_t\mid C_t)-H(Y_t\mid C_t,S)=I(Y_t;S\mid C_t).
\]
Now reveal the records of all edges at $o$ round by round: first the identifiers $Y_0$, then the sends $U_1:=(U_{1,1},\dots,U_{d,1})$, then the replies $Y_1$, and so on. With $D_t:=(D_{1,t},\dots,D_{d,t})$, the chain rule gives
\[
  I(S;X_1,\dots,X_d\mid A)=\sum_{t=0}^r I(S;Y_t\mid C_t)+\sum_{t=1}^r I(S;U_t\mid D_t).
\]
The left side equals $H(S\mid A)\le kh$, because $S$ is a function of $X_1,\dots,X_d$, and every term on the right is nonnegative. Hence $\sum_{t}\sum_{i}I(Y_{i,t};S\mid C_{i,t})\le kh$. Drop the $k$ sample edges from the inner sum. A permutation of the remaining $d-k$ edges fixes $S$, so by exchangeability the quantity $\sum_t I(Y_{i,t};S\mid C_{i,t})$ is the same for all of them, and each is at most $kh/(d-k)$. Finally $kh/(d-k)\le Kh/(d-K)$ because $k<K$.
\end{proof}

\section{A causal substitute}\label{sec:substitute}

For $j\in\{1,2\}$, the \emph{$j$-record} of $o$ is $Z_j:=(A,S,X_1,\dots,X_j)$, in which $e_1,\dots,e_j$ are designated. We write its values as
\[
  z=\bigl(a,s,(b_1,\tau_1),\dots,(b_j,\tau_j)\bigr),\qquad\tau_i=(u_{i,1},y_{i,1},\dots,u_{i,r},y_{i,r}),
\]
so that $b_i$ is the identifier across $e_i$ and $\tau_i$ is the transcript of $e_i$ seen from $o$. Let $P_j$ be the law of $Z_j$, and let $\nu_a$ be the conditional law of $S$ given $A=a$.

\paragraph{The send kernel.}
For $t\in[r]$ let
\[
  q_t(u\mid s,\mathsf d):=\Pr\bigl[U_{1,t}=u\bigm|S=s,\,D_{1,t}=\mathsf d\bigr]
\]
when the conditioning event has positive probability, and let $q_t(\cdot\mid s,\mathsf d)$ be a fixed distribution on $\Sigma$ otherwise. By exchangeability, the same kernel describes $U_{2,t}$ given $(S,D_{2,t})$.

\begin{definition}[Causal substitute]\label{def:substitute}
The law $Q_j$ of a $j$-record is generated as follows. Draw $A\sim\mu$ and $S\sim\nu_A$. Then, independently for each $i\in[j]$ given $(A,S)$, draw $Y_{i,0}\sim\mu$, and for $t=1,\dots,r$ draw $U_{i,t}\sim q_t(\cdot\mid S,D_{i,t})$ and then $Y_{i,t}\sim\kappa_t(\cdot\mid C_{i,t})$.
\end{definition}

The law $Q_j$ describes a \emph{substitute root}. It draws its sample $S$ in advance and afterwards chooses every message on a designated edge from $S$ and the history of that edge alone, while the far ends of the designated edges are genuine branches. On each designated edge this is a legitimate two-party protocol in which the root's private input is $(A,S)$. In contrast to the conditional law of $X_1$ given $S$, nothing here requires the branch to know the sample. The sample serves only as a seed. Nothing forces the substitute's messages to be consistent with the messages recorded in it.

\begin{lemma}[One designated edge]\label{lem:oneedge}
$\KL{P_1}{Q_1}=\sum_{t=0}^r I(Y_{1,t};S\mid C_{1,t})\le\alpha$.
\end{lemma}

\begin{proof}
Expand $\KL{P_1}{Q_1}$ by the chain rule~\ref{F:chain}, revealing $(A,S)$ first, then $Y_{1,0}$, and then $U_{1,1},Y_{1,1},\dots,U_{1,r},Y_{1,r}$. The pair $(A,S)$ has the same law under both measures, so its term vanishes. Given $(A,S)$ and the past of $e_1$, the law of $U_{1,t}$ under $P_1$ is $q_t(\cdot\mid S,D_{1,t})$, because $D_{1,t}$ contains $A$, and this is also its law under $Q_1$; these terms vanish too. Given $(S,C_{1,t})$, the law of $Y_{1,t}$ under $P_1$ is $\Pr[Y_{1,t}=\cdot\mid S,C_{1,t}]$, while under $Q_1$ it is $\kappa_t(\cdot\mid C_{1,t})$. By \cref{lem:factorization}, the latter equals $\Pr[Y_{1,t}=\cdot\mid C_{1,t}]$ on the support of $P_1$. For $t=0$, the same holds because $Y_{1,0}$ is independent of $A$. By~\ref{F:mi} the expected divergence of the reply at round $t$ is therefore $I(Y_{1,t};S\mid C_{1,t})$. Summing over $t$ and applying \cref{lem:budget} with $i=1$ proves the lemma.
\end{proof}

\begin{lemma}[Two designated edges]\label{lem:twoedges}
$\KL{P_2}{Q_2}=I(X_1;X_2\mid A,S)+2\,\KL{P_1}{Q_1}\le\beta$, where $\beta:=h/K+2\alpha$.
\end{lemma}

\begin{proof}
Both measures give $(A,S)$ the law $\mu(a)\nu_a(s)$. Under $Q_2$ the records $X_1,X_2$ are independent given $(A,S)$, each with the conditional law $Q_1(\cdot\mid A,S)$. Under $P_2$, the conditional law of each of them given $(A,S)$ is $P_1(\cdot\mid A,S)$; for $X_2$ this uses exchangeability. Therefore, for $z=(a,s,x_1,x_2)$ in the support of $P_2$,
\[
  \log\frac{P_2(z)}{Q_2(z)}=\log\frac{P_2(x_1,x_2\mid a,s)}{P_1(x_1\mid a,s)P_1(x_2\mid a,s)}+\log\frac{P_1(x_1\mid a,s)}{Q_1(x_1\mid a,s)}+\log\frac{P_1(x_2\mid a,s)}{Q_1(x_2\mid a,s)}.
\]
Taking expectations under $P_2$ gives $I(X_1;X_2\mid A,S)+2\,\KL{P_1}{Q_1}$ by~\ref{F:mi}. The bound follows from \cref{lem:pinning,lem:oneedge}.
\end{proof}

\paragraph{Local likelihoods.}
We now factor $P_j$ and $Q_j$ into a part that concerns the root and a part that concerns the designated branches. The second part is the same for both laws. For a $j$-record $z$ we define two root factors.
\begin{itemize}[itemsep=2pt]
\item $F_j(z)$ is a probability over the private data of $o$ and the data of its $d-j$ branches at non-designated edges. Fix $\id(o)=a$, and suppose that across every designated edge $e_i$ sits a vertex with identifier $b_i$ that sends $y_{i,1},\dots,y_{i,r}$ regardless of what it receives. Then $F_j(z)$ is the probability that $o$ sends $u_{i,1},\dots,u_{i,r}$ on every designated edge $e_i$ and that its sample equals $s$.
\item $G_j(z):=\nu_a(s)\prod_{i=1}^j\prod_{t=1}^r q_t(u_{i,t}\mid s,D_{i,t})$, where every history $D_{i,t}$ is read off $z$.
\end{itemize}

\begin{lemma}[Local likelihoods]\label{lem:likelihood}
For every $j$-record $z$,
\[
  P_j(z)=\mu(a)\,F_j(z)\prod_{i=1}^j\mu(b_i)\,\omega(a;b_i,\tau_i)\qquad\text{and}\qquad
  Q_j(z)=\mu(a)\,G_j(z)\prod_{i=1}^j\mu(b_i)\,\omega(a;b_i,\tau_i).
\]
In particular, $P_j(z)/Q_j(z)=F_j(z)/G_j(z)$ whenever $P_j(z)>0$.
\end{lemma}

\begin{proof}
As in the proof of \cref{lem:factorization}, the event $\{Z_j=z\}$ is the intersection of two kinds of events. The first concerns $\Omega_0$ and the non-designated branches: $A=a$, the root sends the prescribed messages on the designated edges when it receives the prescribed replies, and its sample equals $s$. The sample is determined by these data together with the replies on the designated edges. The second kind concerns the designated branches $\Omega_i$, for $i\le j$: $\id(x_i)=b_i$ and the branch replies as prescribed. These events are independent, with probabilities $\mu(a)F_j(z)$ and $\mu(b_i)\,\omega(a;b_i,\tau_i)$ respectively. This proves the formula for $P_j$. The formula for $Q_j$ is the product of the probabilities of the sampling steps in \cref{def:substitute}, simplified by~\eqref{eq:telescope}.
\end{proof}

\section{From a path to the triangle}\label{sec:triangle}

Let
\begin{equation}\label{eq:delta}
  \delta:=\sqrt{\beta+2\alpha}=\sqrt{h/K+4\alpha}.
\end{equation}

\subsection{The path inside the tree}

Consider the path $x_1\,o\,x_2$ in $T_d$, with $e_1=ox_1$ and $e_2=ox_2$. We designate $e_1$ and $e_2$ at $o$, the edge $e_1$ at $x_1$, and the edge $e_2$ at $x_2$. Each of the three vertices has its own sample. The \emph{path record} consists of the three identifiers $a=\id(o)$, $b=\id(x_1)$, $c=\id(x_2)$, the three samples $s_o,s_{x_1},s_{x_2}$, and the transcripts $\tau_1,\tau_2$ of $e_1,e_2$ seen from $o$. Seen from $o$, it contains the $2$-record $z_o=(a,s_o,(b,\tau_1),(c,\tau_2))$. Seen from $x_1$ and $x_2$, it contains the $1$-records $z_{x_1}=(b,s_{x_1},(a,\tau_1^{\rev}))$ and $z_{x_2}=(c,s_{x_2},(a,\tau_2^{\rev}))$, where $\tau^{\rev}$ swaps the roles of sent and received messages.

Let $P^+$ be the law of the path record. The event that the path record takes a given value is the intersection of three independent events. They concern, respectively, $o$ with its $d-2$ non-designated branches, $x_1$ with its $d-1$ branches away from $o$, and $x_2$ with its $d-1$ branches away from $o$. By \cref{lem:symmetry}(b), each of $x_1,x_2$ together with its branches away from $o$ looks exactly like $o$ with one designated edge. As in \cref{lem:likelihood}, this gives
\begin{equation}\label{eq:Pplus}
  P^+=\mu(a)\mu(b)\mu(c)\,F_2(z_o)\,F_1(z_{x_1})\,F_1(z_{x_2}).
\end{equation}
We compare $P^+$ with
\begin{equation}\label{eq:Rplus}
  R^+:=\mu(a)\mu(b)\mu(c)\,G_2(z_o)\,G_1(z_{x_1})\,G_1(z_{x_2}).
\end{equation}
This is a probability distribution. It is the law of the path record in the \emph{substituted path}, in which each of $o,x_1,x_2$ independently draws an identifier from $\mu$ and then a sample from $\nu$ of that identifier. On each of the two edges, in every round, both endpoints simultaneously draw their messages from $q_t$, given their own sample and the history of the edge as they see it.

\begin{lemma}[The path]\label{lem:path}
$\KL{P^+}{R^+}=\KL{P_2}{Q_2}+2\,\KL{P_1}{Q_1}\le\beta+2\alpha=\delta^2$.
\end{lemma}

\begin{proof}
Under $P^+$, the record $z_o$ has law $P_2$, and by \cref{lem:symmetry}(b) the records $z_{x_1}$ and $z_{x_2}$ have law $P_1$. The divergences in \cref{lem:oneedge,lem:twoedges} are finite, so $Q_j>0$, and hence $G_j>0$, on the support of $P_j$. Therefore all $G$-factors in~\eqref{eq:Rplus} are positive on the support of $P^+$, and
\[
  \log\frac{P^+}{R^+}=\log\frac{F_2(z_o)}{G_2(z_o)}+\log\frac{F_1(z_{x_1})}{G_1(z_{x_1})}+\log\frac{F_1(z_{x_2})}{G_1(z_{x_2})}.
\]
By \cref{lem:likelihood}, $F_j/G_j=P_j/Q_j$ on the support of $P_j$. Taking expectations under $P^+$, the three terms become $\KL{P_2}{Q_2}$, $\KL{P_1}{Q_1}$ and $\KL{P_1}{Q_1}$. The bound follows from \cref{lem:oneedge,lem:twoedges}.
\end{proof}

The proof uses nothing but linearity of expectation. Under $P^+$ the three local records are far from independent, and we never need them to be.

Let $R_2$ be the law of $z_o$ under $R^+$. It keeps the identifiers $b,c$ of the endpoints and drops their samples.

\begin{corollary}\label{cor:path}
$\TV(P_2,Q_2)\le\delta$ and $\TV(P_2,R_2)\le\delta$.
\end{corollary}

\begin{proof}
The first bound follows from \cref{lem:twoedges} and Pinsker's inequality~\ref{F:pinsker}, since $\beta\le\delta^2$. For the second, the law of $z_o$ under $P^+$ is $P_2$. Hence $\TV(P_2,R_2)\le\TV(P^+,R^+)\le\delta$ by~\ref{F:dp}, \ref{F:pinsker} and \cref{lem:path}.
\end{proof}

\subsection{The triangle}

Let $\Ttri$ be the graph that consists of a triangle $o_1o_2o_3$ in which every $o_v$ is also joined to $d-2$ further vertices, each the top vertex of a separate copy of a branch of $T_d$. Every vertex of $\Ttri$ has degree $d$, and every edge outside the triangle is a bridge. The data of $\Ttri$ are distributed as in $T_d$. At each $o_v$ we designate the two triangle edges and fix a sample of $k$ edges to its branches. Let $z_v$ be the $2$-record of $o_v$, and let $\Ptri$ be the law of the \emph{triangle record}. It consists of the three identifiers, the three samples, and the transcripts of the three triangle edges, or equivalently of the triple $(z_1,z_2,z_3)$.

From the point of view of $o_v$, the graph $\Ttri$ looks exactly like $T_d$ up to its two designated edges. The vertex $o_v$ has the same kind of data and the same $d-2$ non-designated branches. The same function $F_2$ therefore describes the compatibility of $o_v$ with its record. In the triangle every edge is designated at both endpoints, so no branch weights appear, and the argument of \cref{lem:likelihood} gives
\begin{equation}\label{eq:Ptri}
  \Ptri=\prod_{v=1}^3\mu(a_v)\,F_2(z_v).
\end{equation}
Define
\begin{equation}\label{eq:Rtri}
  \Rtri:=\prod_{v=1}^3\mu(a_v)\,G_2(z_v).
\end{equation}
This is the law of the triangle record in the \emph{substituted triangle}, in which every $o_v$ independently draws an identifier $a_v\sim\mu$ and a sample $s_v\sim\nu_{a_v}$. On every triangle edge, both endpoints then draw their messages from $q_t$, given their own sample and the history of the edge.

\begin{lemma}[Same local views]\label{lem:marginals}
For every $v\in\{1,2,3\}$, the law of $z_v$ under $\Rtri$ is $R_2$.
\end{lemma}

\begin{proof}
By symmetry it suffices to take $v=1$. Under $\Rtri$, given the three pairs $(a_v,s_v)$, the three edges run independent two-party protocols. Each protocol yields a normalized distribution over transcripts. Summing~\eqref{eq:Rtri} over the transcript of $o_2o_3$ therefore leaves exactly~\eqref{eq:Rplus}, with $o_1$ in the role of $o$ and $o_2,o_3$ in the roles of $x_1,x_2$. Discarding the samples of $o_2$ and $o_3$ yields $R_2$.
\end{proof}

\begin{lemma}[Local deficits]\label{lem:deficit}
For a $2$-record $z$ let $\varphi(z):=\bigl(1-F_2(z)/G_2(z)\bigr)_+$ if $G_2(z)>0$, and $\varphi(z):=0$ otherwise. Then
\[
  \E_{Q_2}[\varphi]=\TV(P_2,Q_2)\le\delta\qquad\text{and}\qquad\E_{R_2}[\varphi]\le3\delta.
\]
\end{lemma}

\begin{proof}
If $G_2(z)>0$, then by \cref{lem:likelihood} $Q_2(z)\varphi(z)=\bigl(Q_2(z)-P_2(z)\bigr)_+$; when the common factor $\mu(a)\prod_i\mu(b_i)\,\omega(a;b_i,\tau_i)$ vanishes, both sides are zero. If $G_2(z)=0$, then $Q_2(z)=0$ and both sides are again zero. Summing over $z$ gives $\E_{Q_2}[\varphi]=\TV(P_2,Q_2)\le\delta$ by \cref{cor:path}. The function $\varphi$ is defined through the root factors alone, and it takes values in $[0,1]$. By \cref{cor:path}, $\TV(R_2,Q_2)\le\TV(R_2,P_2)+\TV(P_2,Q_2)\le2\delta$, and~\ref{F:test} gives $\E_{R_2}[\varphi]\le\E_{Q_2}[\varphi]+2\delta\le3\delta$.
\end{proof}

\begin{lemma}[The triangle]\label{lem:triangle}
$\TV(\Ptri,\Rtri)\le9\delta$.
\end{lemma}

\begin{proof}
For nonnegative reals $x_1,x_2,x_3$ we have
\begin{equation}\label{eq:product}
  \Bigl(1-\prod_v x_v\Bigr)_+\le\sum_v(1-x_v)_+.
\end{equation}
Indeed, with $x'_v:=\min(x_v,1)$ we get $\prod_v x_v\ge\prod_v x'_v$, and $1-\prod_v x'_v\le\sum_v(1-x'_v)=\sum_v(1-x_v)_+$ by the union bound for numbers in $[0,1]$. Now $\TV(\Ptri,\Rtri)=\sum(\Rtri-\Ptri)_+$, and only records in the support of $\Rtri$ contribute, so all the $G_2(z_v)$ are positive there. By~\eqref{eq:Ptri} and~\eqref{eq:Rtri},
\[
  \TV(\Ptri,\Rtri)=\E_{\Rtri}\Bigl(1-\prod_{v=1}^3\frac{F_2(z_v)}{G_2(z_v)}\Bigr)_{\!+}\le\sum_{v=1}^3\E_{\Rtri}\bigl[\varphi(z_v)\bigr]=3\,\E_{R_2}[\varphi]\le9\delta,
\]
using~\eqref{eq:product}, \cref{lem:marginals}, and \cref{lem:deficit}.
\end{proof}

We stress what the argument avoids. It never computes an expectation under the unknown law $\Ptri$. It needs no lower bound on $\Ptri/\Rtri$, and it does not need $\Rtri$ to be absolutely continuous with respect to $\Ptri$. Large likelihood ratios are harmless, because $(1-x)_+$ vanishes for $x\ge1$.

\subsection{Local indistinguishability}

For a vertex with two designated edges, its \emph{interior} consists of its own data and the data of its $d-2$ non-designated branches. Given the $2$-record of the vertex, the interior determines the whole execution inside the vertex and its non-designated branches. The only messages that enter this region from outside travel on the designated edges, and they are part of the record.

\begin{theorem}[Local indistinguishability]\label{thm:local}
Let $\mathcal E$ be an event determined by the $2$-record and the interior of a vertex. Let $\mathcal E_\triangle$ be this event at $o_v$ in $\Ttri$, for some $v\in\{1,2,3\}$, with the triangle edges designated. Let $\mathcal E_T$ be this event at $o$ in $T_d$, with $e_1,e_2$ designated. Then
\[
  \bigl|\Pr[\mathcal E_\triangle]-\Pr[\mathcal E_T]\bigr|\le10\delta.
\]
\end{theorem}

\begin{proof}
By~\ref{F:dp}, \cref{lem:triangle,lem:marginals}, and \cref{cor:path}, the law of $z_v$ under $\Ptri$ satisfies
\[
  \TV\bigl(\mathrm{law}_{\Ptri}(z_v),P_2\bigr)\le\TV(\Ptri,\Rtri)+\TV(R_2,P_2)\le10\delta.
\]
It remains to show that, given the record, the interior has the same conditional law in both experiments. Let $\iota$ be a value of the interior, and let $\chi(z,\iota)\in\{0,1\}$ indicate that the identifier in $\iota$ is $a$ and that the vertex with interior $\iota$, fed with the neighbor identifiers and the incoming messages of $z$, produces the outgoing messages and the sample of $z$. By definition, $\mu(a)F_2(z)=\sum_\iota\Pr[\text{interior}=\iota]\,\chi(z,\iota)$. In $T_d$, the proof of \cref{lem:likelihood} shows that $\Pr[z_o=z,\text{interior}=\iota]$ is $\Pr[\text{interior}=\iota]\,\chi(z,\iota)$ times a factor that does not depend on $\iota$. The same holds in $\Ttri$ for $o_v$, where the factor collects the contributions of the other two triangle vertices, summed over their samples and the transcript of the opposite edge. In both experiments the conditional law of the interior given the record $z$ is therefore $\Pr[\text{interior}=\iota]\,\chi(z,\iota)/\bigl(\mu(a)F_2(z)\bigr)$. Applying this common kernel to the two record laws does not increase their distance~\ref{F:dp}, and $\mathcal E$ is a function of the record and the interior.
\end{proof}

\section{Proof of the main theorem}\label{sec:proof}

Let $\cA$ be an algorithm with bandwidth $B\le c\log n$, for a constant $c\ge1$, that solves triangle detection with success probability $1/2+\eps$, for a constant $\eps>0$. Let $\ell:=\log n$, and set
\begin{equation}\label{eq:params}
  d:=\lceil\ell^6\rceil,\qquad r:=\Bigl\lfloor\frac{\ell}{200\log\ell}\Bigr\rfloor,\qquad L:=8(r+2),\qquad\rho:=r+3,\qquad m:=d-2.
\end{equation}
We show that if $n$ is large enough in terms of $\eps$ and $c$, then $\cA$ cannot run in $r$ rounds. By padding, it then cannot run in fewer rounds either. Taking $\eps=1/6$ proves \cref{thm:main}, and the argument works for every constant $\eps>0$.

\paragraph{The two graphs.}
The graph $\Gyes$ starts with a triangle $o_1o_2o_3$. Each $o_v$ gets $d-2$ children, and every other vertex of depth less than $L$ gets $d-1$ children; here the \emph{depth} of a vertex is its distance from the triangle. The resulting graph has
\[
  M:=3\Bigl(1+(d-2)\sum_{j=0}^{L-1}(d-1)^j\Bigr)=3(d-1)^L
\]
vertices. Since $\log d\le6\log\ell+1$, we have $\log M\le 2+8(r+2)\log d\le0.24\,\ell+o(\ell)$, and hence $M\le n^{1/4}$ for large $n$. A path on the remaining $n-M$ vertices is attached to one leaf. Finally, $\Gno:=\Gyes-o_2o_3$. Both graphs are connected, have $n$ vertices and maximum degree $d$. The graph $\Gyes$ has exactly one cycle, the triangle, and $\Gno$ is a tree; see \cref{fig:instance}.

\paragraph{Inputs and coupling.}
The identifiers are a uniformly random bijection $V\to[n]$, and the port numberings are independent and uniform. We run $\cA$ on both graphs with the same identifiers, private strings and public string. Port numberings are also the same, except that at $o_2$ and $o_3$ the port numbering in $\Gno$ is the one induced by deleting $o_2o_3$. Let $a_{\mathrm{yes}}$ and $a_{\mathrm{no}}$ be the acceptance probabilities. By correctness, $a_{\mathrm{yes}}\ge1/2+\eps$ and $a_{\mathrm{no}}\le1/2-\eps$. Under the coupling,
\begin{equation}\label{eq:gap}
  2\eps\le a_{\mathrm{yes}}-a_{\mathrm{no}}\le\Pr[\Gyes\text{ accepts and }\Gno\text{ rejects}].
\end{equation}

\begin{claim}\label{cl:local}
If a vertex has different outputs in the two executions, then its depth in $\Gyes$ is at most $r$.
\end{claim}

\begin{proof}
Let $Z:=\{o_2,o_3\}$. We show by induction on $t$ that every vertex $z$ with $\mathrm{dist}_{\Gno}(z,Z)>t$ is in the same state after $t$ rounds in both executions. For $t=0$, such a vertex is not in $Z$. Its neighbors, its data, and the identifiers of its neighbors coincide in both graphs. For $t\ge1$, a vertex $z\notin Z$ has the same neighbors in both graphs. Each of them is at distance more than $t-1$ from $Z$, so by induction it is in the same state after $t-1$ rounds and sends $z$ the same message in round $t$. Hence a vertex with different outputs satisfies $\mathrm{dist}_{\Gyes}(z,Z)\le\mathrm{dist}_{\Gno}(z,Z)\le r$, and its depth is at most $r$.
\end{proof}

\paragraph{Near and far events.}
The \emph{sector} of $o_v$ consists of $o_v$ and the vertices of depth at most $\rho$ in the subtrees of its $d-2$ children. Equivalently, it is the $\rho$-sector of $o_v$ when the triangle edges are designated. Let $N$ be the event that some vertex of the three sectors outputs yes in $\Gyes$. The sectors contain all vertices of depth at most $\rho\ge r$. By \cref{cl:local}, if $\Gyes$ accepts and $\Gno$ rejects then $N$ occurs: the vertex that says yes in $\Gyes$ changes its output, so its depth is at most $r$.

For the far events, let $c_1,\dots,c_m$ be the children of $o_1$. In the subtree of $c_j$ pick a vertex $t_j$ of depth $5(r+2)$ and one child $t'_j$ of $t_j$. The \emph{test sector} of $t_j$ consists of $t_j$ and the vertices at distance at most $\rho$ from $t_j$ in the subtrees of its children other than $t'_j$. In other words, it is the $\rho$-sector of $t_j$ when the edges to its parent and to $t'_j$ are designated. Let $\mathcal T_j$ be the event that some vertex of the test sector outputs yes.

After $r$ rounds, the output of a vertex is determined by the data of the vertices within distance $r$ of it and the identifiers of the vertices at distance $r+1$. Hence $N$ is determined by the data of the set $\mathcal N$ of vertices of depth at most $\rho+r+1=2r+4$. Likewise, $\mathcal T_j$ is determined by the data of the ball $\mathcal B_j$ of radius $2r+4$ around $t_j$. The vertices of $\mathcal B_j$ have depths between $3(r+2)$ and $7(r+2)<L$. So the balls lie inside the tree part of the graph, they avoid $o_2,o_3$ and $\mathcal N$, and since they lie in subtrees of different children of $o_1$ they are pairwise disjoint. In particular, each $\mathcal B_j$ looks the same in $\Gyes$ and $\Gno$. If $\Gno$ rejects, every vertex outputs no in $\Gno$, and therefore no $\mathcal T_j$ occurs. Combined with~\eqref{eq:gap},
\begin{equation}\label{eq:reduction}
  2\eps\le\Pr\Bigl[N\cap\bigcap_{j=1}^m\overline{\mathcal T_j}\Bigr].
\end{equation}

\paragraph{From distinct to independent identifiers.}
The event in~\eqref{eq:reduction} is determined by the data of the $M$ vertices of depth at most $L$. A uniformly random injection of these vertices into $[n]$ has the law of independent uniform identifiers conditioned on having no collision. Collisions occur with probability at most $\binom M2/n$, so the two laws are within total variation distance $\binom M2/n\le M^2/n$. Let $\Prp$ denote probabilities in the modified experiment, where the identifiers of these $M$ vertices are independent and uniform. Then
\begin{equation}\label{eq:collisions}
  \Pr\Bigl[N\cap\bigcap_j\overline{\mathcal T_j}\Bigr]\le\Prp\Bigl[N\cap\bigcap_j\overline{\mathcal T_j}\Bigr]+\frac{M^2}{n}.
\end{equation}
Under $\Prp$ the data of $\mathcal N,\mathcal B_1,\dots,\mathcal B_m$ are independent, so the events $N,\mathcal T_1,\dots,\mathcal T_m$ are independent.

\paragraph{Applying local indistinguishability.}
Fix the public random string, and let $p$ be the probability that some vertex of the $\rho$-sector of $o$ in $T_d$ outputs yes, with $e_1,e_2$ designated. Under $\Prp$, the data of $\mathcal N$ has the same law as the data of the corresponding region of $\Ttri$, since up to depth $L-1$ the graph $\Gyes$ is a triangle with $d$-regular branches. The event that some vertex of the sector of $o_v$ says yes is determined by the $2$-record and the interior of $o_v$. By \cref{thm:local} its probability is at most $p+10\delta$, so $\Prp[N]\le3(p+10\delta)$. Each ball $\mathcal B_j$ is isomorphic to the ball of radius $2r+4$ around $o$ in $T_d$, by an isomorphism that maps the designated edges of $t_j$ to $e_1,e_2$. All of its vertices at distance less than $2r+4$ from $t_j$ have degree $d$, and under $\Prp$ its data is distributed as in $T_d$. Hence $\Prp[\mathcal T_j]=p$. By independence,
\begin{equation}\label{eq:final}
  \Prp\Bigl[N\cap\bigcap_j\overline{\mathcal T_j}\Bigr]\le3(p+10\delta)(1-p)^m\le3p(1-p)^m+30\delta\le\frac{3}{m+1}+30\delta.
\end{equation}
The last step uses $(m+1)p(1-p)^m\le1$, which holds because the left side is the probability of exactly one success in $m+1$ independent trials with success probability $p$.

\paragraph{The calculation.}
Since $\delta$ does not depend on the public random string, combining~\eqref{eq:reduction}, \eqref{eq:collisions} and~\eqref{eq:final} and averaging over the public random string gives
\[
  2\eps\le\frac{3}{m+1}+30\delta+\frac{M^2}{n}.
\]
We show that the right side tends to zero. First, $m=d-2\to\infty$ and $M^2/n\le n^{-1/2}$. Next, $K=\lfloor\sqrt d\rfloor\ge\ell^3-1$ and $d\ge K^2$, so $d-K\ge K^2/2$ and $\alpha=Kh/(d-K)\le2h/K$. Hence $\delta^2=h/K+4\alpha\le9h/K$. Finally,
\[
  h=\ell+2r(B+1)\le\ell+\frac{2\ell(c\ell+1)}{200\log\ell}=O\Bigl(\frac{\ell^2}{\log\ell}\Bigr),
  \qquad\text{so}\qquad
  \delta^2=O\Bigl(\frac{1}{\ell\log\ell}\Bigr).
\]
For large $n$ the right side is smaller than $2\eps$, a contradiction. This proves \cref{thm:main}. \qed

\section{Extensions}\label{sec:extensions}

We now show that the lower bound survives global knowledge of the input and extends to other bandwidths.

\subsection{Knowledge of the degree sequence}\label{sec:degrees}

Our model does not tell the vertices how many edges the graph has. For the graphs of \cref{sec:proof} this information would be decisive, since a connected graph is a tree exactly when it has $n-1$ edges. The lower bound nevertheless holds when every vertex is told the number of edges, and even the entire degree sequence.

\begin{proposition}\label{prop:degrees}
\Cref{thm:main} holds even if all vertices know in advance the number of edges and the degree sequence of the input graph.
\end{proposition}

\begin{figure}[t]
\centering
\begin{tikzpicture}[x=1cm,y=1cm,line cap=round]
\foreach \sx/\lab in {0/{$\Gyes$: one triangle},7.1/{$\Gno'$: one four-cycle}}{
 \begin{scope}[shift={(\sx,0)}]
 \coordinate (u) at (0,1.1); \coordinate (v) at (0,-.18);
 \coordinate (w) at (1,.46); \coordinate (z) at (2,.46);
 \coordinate (x) at (3,.46); \coordinate (y) at (4,.46);
 \draw[thick] (u)--(w)--(v) (w)--(z)--(x);
 \ifdim\sx pt<1pt\draw[very thick,red!75!black] (u)--(v) (x)--(y);
 \else\draw[very thick,blue!60!black] (u) to[bend left=18] (x) (v) to[bend right=24] (y);\fi
 \draw[gray!60] (y) -- +(20:0.5) (y) -- +(0:0.5) (y) -- +(-20:0.5);
 \foreach \p in {u,v,w,z,x,y}{\fill (\p) circle (2.1pt);}
 \node[left] at (u){$u$};\node[left] at (v){$v$};
 \foreach \p in {w,z,x}{\node[below] at (\p){$\p$};}
 \node[above right=-1pt] at (y){$y$};
 \node[font=\small] at (2,-.75){\lab};
 \end{scope}}
\end{tikzpicture}
\caption{The degree-preserving modification behind \cref{prop:degrees}. Here $u=o_2$, $v=o_3$ and $w=o_1$, the vertex $z$ is a child of $w$, $x$ is a child of $z$, and $y$ is a child of $x$. The red edges of $\Gyes$ are replaced by the blue edges of $\Gno'$. Every vertex keeps its degree, the number of edges is unchanged, the subtree of $y$ (gray) moves to $v$, and the only cycle of $\Gno'$ is $u\,w\,z\,x$.}
\label{fig:swap}
\end{figure}
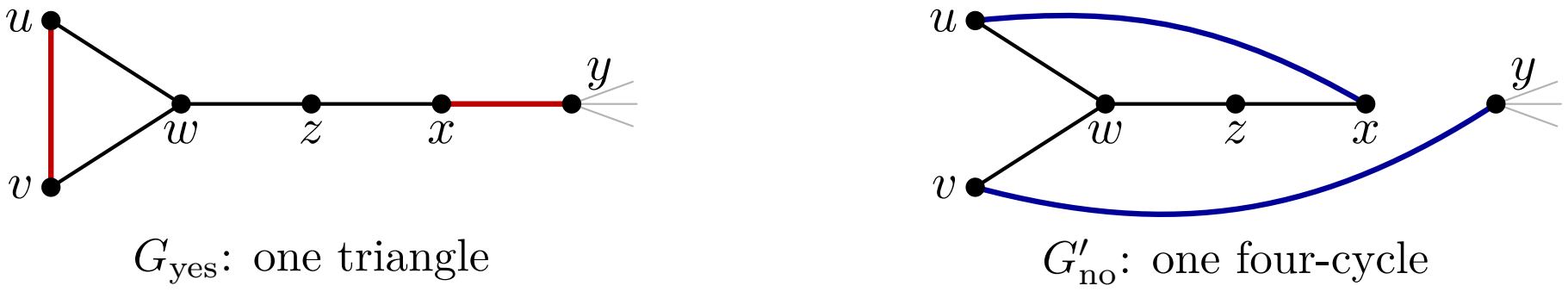

\begin{proof}
We keep $\Gyes$ and the parameters of \cref{sec:proof}, and change the no-instance; see \cref{fig:swap}. Let $u:=o_2$, $v:=o_3$ and $w:=o_1$. Let $z$ be a child of $w$, $x$ a child of $z$, and $y$ a child of $x$, of depths $1$, $2$ and $3$. Let $\Gno'$ be obtained from $\Gyes$ by deleting $uv$ and $xy$ and inserting $ux$ and $vy$. In the port numberings, $ux$ takes over the port of $uv$ at $u$ and the port of $xy$ at $x$, and $vy$ takes over the remaining two ports. Every vertex keeps its degree, and the number of edges is still $n$. The graph $\Gno'$ is connected, since the subtree of $y$ now hangs from $v$, and its only cycle is $u\,w\,z\,x$, of length four. Because $\Gyes$ and $\Gno'$ have the same number of edges and the same degree sequence, these quantities can be hard-wired into $\cA$, and also into the experiments of \cref{sec:tree,sec:substitute,sec:triangle}.

The proof of \cref{cl:local} with $Z:=\{u,v,x,y\}$, using distances in the common subgraph $\Gyes-\{uv,xy\}$, shows the following. A vertex with different outputs is within distance $r$ of $Z$ in $\Gyes$, so its depth is at most $r+3=\rho$. Hence it lies in one of the three sectors, which is why we chose $\rho=r+3$. The balls $\mathcal B_j$ have depths at least $3(r+2)>3$, so they contain no vertex of $Z$ and look the same in $\Gyes$ and $\Gno'$. This holds even for a ball inside the subtree of $y$, which moves as a whole. The rest of the proof of \cref{thm:main} applies verbatim.
\end{proof}

\subsection{Other bandwidths}\label{sec:bandwidth}

The bandwidth enters our proof only through the entropy bound $h=\log n+2r(B+1)$, so the argument adapts to other message sizes.

\begin{proposition}\label{prop:bandwidth}
Let $1\le B\le n^{o(1)}$. With $B$-bit messages, every randomized algorithm that solves triangle detection with success probability at least $2/3$ requires $\Omega(\log n/\log(B\log n))$ rounds. In particular, the bound of \cref{thm:main} holds for every bandwidth $B\le\polylog n$.
\end{proposition}

\begin{proof}
Set $d:=\lceil(B\log n)^3\rceil$ and $r:=\lfloor\log n/(100\log(B\log n))\rfloor$, and keep the other parameters of~\eqref{eq:params}. Then $h=O(B\log n)$ and $K\ge(B\log n)^{3/2}-1$, so $\delta=O\bigl((B\log n)^{-1/4}\bigr)$. Moreover, $\log M\le0.24\log n+O\bigl(\log n/\log(B\log n)+\log(B\log n)\bigr)$, which is at most $\frac14\log n$ for large $n$ because $\log(B\log n)=o(\log n)$. The rest of the proof in \cref{sec:proof} goes through unchanged.
\end{proof}

For one-bit messages, \cref{prop:bandwidth} gives a lower bound of $\Omega(\log n/\log\log n)$ rounds for randomized algorithms, which complements the $\Omega(\log n)$ lower bound for deterministic algorithms of~\cite{FGKO18}.

\section{Conclusion and open problems}\label{sec:open}

We have shown that triangle detection in \CONGEST{} requires $\Omega(\log n/\log\log n)$ rounds, an exponential improvement over the previous lower bound. The proof hides a triangle in a high-degree tree and analyzes it with a simple but robust principle. We simulate the vertex on a tree, where branches respond independently. We then transfer the comparison to the cycle through local likelihood ratios. Several questions remain open.

\begin{enumerate}[leftmargin=*,itemsep=3pt]
\item \emph{Is the complexity of triangle detection $\Theta(\log n)$?} A stronger lower bound must use denser graphs than ours: Huang, Pettie, Zhang, and Zhang~\cite[Theorem~15]{HPZZ21} list all triangles in $O(\log n/\log\log n)$ rounds in graphs whose edges can be covered by $\log^{2-\Omega(1)}n$ forests. Our prediction budget relies on the tree factorization of \cref{lem:factorization}, which fails as soon as the branches of a vertex can communicate with each other. Finding a substitute for it is the main obstacle we see. In the other direction, a lower bound of $n^{\Omega(1/\log\log n)}$ rounds would imply circuit lower bounds beyond current techniques~\cite{EFFKO22,AS25}, which still leaves a wide gap.
\item \emph{Deterministic algorithms.} Can one prove a stronger lower bound for deterministic algorithms? For one-bit messages, deterministic algorithms are known to need $\Omega(\log n)$ rounds~\cite{FGKO18}.
\item \emph{The dependence on the degree.} Our local theorem needs $rB\ll\sqrt d$, while the set-disjointness intuition suggests that $rB\ll d$ should suffice. The loss comes from the pinning step. Removing it would not improve the bound in terms of $n$, but it would sharpen our understanding of how the complexity depends on the maximum degree $\Delta$. For $\log n\le\Delta\le\polylog n$, the best known upper bound is $O(\Delta/\log n+\log\log\Delta)$ rounds~\cite{HPZZ21}.
\item \emph{Quantum \CONGEST.} Our argument conditions on classical transcripts. Does a similar lower bound hold for quantum algorithms, where triangle detection is known to be easier than listing~\cite{ILM20,Cen21}?
\end{enumerate}

More broadly, we hope that the combination of pinning, causal substitution and local deficits will be useful for other problems under congestion where two-party reductions are not available.

\section*{AI disclosure}
The results in this paper were proved by ChatGPT-6.3 Astra (OpenAI), with the exception of \cref{prop:bandwidth}. Claude Opus 5.5 (Anthropic) derived \cref{prop:bandwidth} and helped with polishing and writing the paper. The authors independently verified the correctness of all proofs.

\bibliographystyle{alphaurl}
\bibliography{references}

\end{document}